\RequirePackage{fix-cm}
\documentclass[twocolumn,epjc3]{svjour3}  
\smartqed  
\RequirePackage{graphicx}
\journalname{Eur. Phys. J. Plus}
\makeatletter
\def\makeheadbox{}
\makeatother
\begin{document}

\title{High-resolution latitude survey of cosmic ray intensity and cross-calibration of PolarquEEEst detectors aboard the Amerigo Vespucci training ship}

\author{M.Abbrescia\thanksref{a,b}
        \and C.Avanzini\thanksref{c,d}
        \and L.Baldini\thanksref{c,d}
        \and G.Batignani\thanksref{c,d}
        \and M.Battaglieri\thanksref{e}
        \and S.Boi\thanksref{f,g}
        \and E.Bossini\thanksref{d}
        \and F.Carnesecchi\thanksref{h}
        \and D.Cavazza\thanksref{h}
        \and C.~Cical\`{o}\thanksref{g}
        \and L.Cifarelli\thanksref{h,i,j}
        \and F.Coccetti\thanksref{j}
        \and E.Coccia\thanksref{k}
        \and A.Corvaglia\thanksref{l}
        \and A.De Caro\thanksref{j,m,n}
        \and D.De Gruttola\thanksref{j,m,n}
        \and S.De Pasquale\thanksref{j,m,n}
        \and L.Galante\thanksref{o}
        \and M.Garbini\thanksref{h,j}
        \and L.E.Ghezzer\thanksref{p}
        \and I.Gnesi\thanksref{j,q}
        \and F.Gramegna\thanksref{r}
        \and E.Gramstad\thanksref{s}
        \and S.Grazzi\thanksref{e,t}
        \and E.S.Haland\thanksref{s}
        \and D.Hatzifotiadou\thanksref{h,u}
        \and P.La Rocca\thanksref{j,v,w,e1}
        \and R.Liotino\thanksref{j}
        \and G.Mandaglio\thanksref{t,w}
        \and A.Margotti\thanksref{h}
        \and G.Maron\thanksref{r}
        \and M.N.Mazziotta\thanksref{b}
        \and R.Nania\thanksref{h,j}
        \and F.Noferini\thanksref{h,j}
        \and F.Nozzoli\thanksref{p}
        \and F.Ould-Saada\thanksref{s}
        \and F.Palmonari\thanksref{h,i}
        \and M.Panareo\thanksref{l,x}
        \and M.P.Panetta\thanksref{l}
        \and R.Paoletti\thanksref{d,y}
        \and C.Pellegrino\thanksref{z}
        \and L.Perasso\thanksref{e}
        \and O.Pinazza\thanksref{h,j,u}
        \and C.Pinto\thanksref{u}
        \and S.Pisano\thanksref{j,aa}
        \and K.Piscicchia\thanksref{j}
        \and L.Quaglia\thanksref{ab}
        \and M.Ras\`a\thanksref{j,v,w}
        \and F.Riggi\thanksref{j,v,w,e1}
        \and G.Righini\thanksref{ac}
        \and C.Ripoli\thanksref{j,m,n}
        \and M.Rizzi\thanksref{b}
        \and B.Sabiu\thanksref{h,i}
        \and G.Sartorelli\thanksref{h,i}
        \and E.Scapparone\thanksref{h}
        \and M.Schioppa\thanksref{q,ad}
        \and G.Scioli\thanksref{h,i}
        \and A.Scribano\thanksref{d,y}
        \and M.Selvi\thanksref{h}
        \and A.Shtimermann\thanksref{z}
        \and M.Taiuti\thanksref{e,ae}
        \and A.Trifir\`o\thanksref{t,w}
        \and M.Trimarchi\thanksref{t,w}
        \and C.Vistoli\thanksref{z}
        \and L.Votano\thanksref{af}
        \and M.C.S.Williams\thanksref{u,ag}
        \and R.Zuyeuski\thanksref{u,ag}
}

\thankstext{e1}{Corresponding authors e-mail: paola.larocca@unict.it, Francesco.Riggi@unict.it}

\institute{
Dipartimento di Fisica "M. Merlin", Universit\`{a} e Politecnico di Bari, Via Amendola 173, 70125 Bari, Italy\label{a}
\and
INFN, Sezione di Bari, Via Orabona 4, 70126 Bari, Italy\label{b}
\and
Dipartimento di Fisica "E. Fermi", Universit\`{a} di Pisa, Largo Bruno Pontecorvo 3, 56127 Pisa, Italy\label{c}
\and
INFN, Sezione di Pisa, Largo Bruno Pontecorvo 3, 56127 Pisa, Italy\label{d}
\and
INFN, Sezione di Genova, Via Dodecaneso 33, 16146 Genova, Italy\label{e}
\and
Dipartimento di Fisica, Universit\`{a} di Cagliari, S.P. Monserrato-Sestu Km 0.700, 09042 Monserrato (CA), Italy\label{f}
\and
INFN, Sezione di Cagliari, S.P. Monserrato-Sestu Km 0.700, 09042 Monserrato (CA), Italy\label{g}
\and
INFN Sezione di Bologna, Viale Carlo Berti Pichat 6-2, 40127 Bologna, Italy\label{h}
\and
Dipartimento di Fisica e Astronomia "A. Righi", Universit\`{a} di Bologna, Viale Carlo Berti Pichat 6-2, 40127 Bologna, Italy\label{i}
\and
Museo Storico della Fisica e Centro Studi e Ricerche "E. Fermi", Via Panisperna 89a, 00184 Roma, Italy\label{j}
\and
Gran Sasso Science Institute, Viale Francesco Crispi 7, 67100 L'Aquila, Italy\label{k}
\and
INFN Sezione di Lecce, Via per Arnesano, 73100 Lecce, Italy\label{l}
\and
Dipartimento di Fisica "E. R. Caianiello", Universit\`{a} di Salerno, Via Giovanni Paolo II 132, 84084 Fisciano (SA), Italy\label{m}
\and
INFN Gruppo Collegato di Salerno, Complesso Universitario di Monte S. Angelo Ed. 6, Via Cintia, 80126 Napoli, Italy\label{n}
\and
Politecnico di Torino, Corso Duca degli Abruzzi 24, 10129 Torino, Italy\label{o}
\and
INFN Trento Institute for Fundamental Physics and Applications, Via Sommarive 14, 38123 Trento, Italy\label{p}
\and
INFN Gruppo Collegato di Cosenza, Via Pietro Bucci, Rende (Cosenza), Italy\label{q}
\and
INFN Laboratori Nazionali di Legnaro, Viale dell'Universit\`{a} 2, 35020 Legnaro, Italy\label{r}
\and
Physics Department, Oslo University, P.O.Box 1048, 0316 Oslo, Norway\label{s}
\and
Dipartimento di Scienze Matematiche e Informatiche, Scienze Fisiche e Scienze della Terra, Universit\`{a} di Messina, Viale Ferdinando Stagno d'Alcontres 31, 98166 Messina, Italy\label{t}
\and
European Organisation for Nuclear Research (CERN), Esplanade des Particules 1, 1211 Geneva 23, Switzerland\label{u}
\and
Dipartimento di Fisica e Astronomia "E. Majorana", Universit\`{a} di Catania, Via S. Sofia 64, 95123 Catania, Italy\label{v}
\and
INFN Sezione di Catania, Via S. Sofia 64, 95123 Catania, Italy\label{w}
\and
Dipartimento di Matematica e Fisica "E. De Giorgi", Universit\`{a} del Salento, Via per Arnesano, 73100 Lecce, Italy\label{x}
\and
Dipartimento di Scienze Fisiche, della Terra e dell'Ambiente, Universit\`{a} di Siena, Via Roma 56, 53100 Siena, Italy\label{y}
\and
INFN-CNAF, Viale Carlo Berti Pichat 6-2, 40127 Bologna, Italy\label{z}
\and
INFN, Laboratori Nazionali di Frascati, Via Enrico Fermi 54, 00044 Frascati (RM), Italy\label{aa}
\and
Dipartimento di Fisica, Universit\`{a} di Torino and INFN, Sezione di Torino, Torino, Italy\label{ab}
\and
CNR, Istituto di Fisica Applicata "Nello Carrara", Via Madonna del Piano 10, 50019 Sesto Fiorentino (FI), Italy\label{ac}
\and
Dipartimento di Fisica, Universit\`{a} della Calabria, Via Pietro Bucci, Rende (CS), Italy\label{ad}
\and
Dipartimento di Fisica, Universit\`{a} di Genova, Via Dodecaneso 33, 16146 Genova, Italy\label{ae}
\and
INFN Laboratori Nazionali del Gran Sasso, Via G. Acitelli 22, 67100 Assergi (AQ), Italy\label{af}
\and
ICSC World Laboratory, Geneva, Switzerland\label{ag}
}

\date{Received: date / Accepted: date}

\maketitle

\begin{abstract}
The present paper reports the results of a cosmic ray measurement campaign  conducted using a scintillator telescope installed aboard the 
training ship Amerigo Vespucci of the Italian Navy, while circumnavigating Italy through the Adriatic and Tyrrhenian seas. Cosmic ray rates, corrected for the barometric effect, were measured as a function of the geographical latitude and of the geomagnetic cutoff. The results were compared with previous data collected by a twin detector during different campaigns across Europe, extending up to and beyond the Arctic Circle. Additionally, this investigation was also intended to cross-validate the performance of this detector, which is being used in different measurement campaigns for a precise latitude survey of the cosmic ray intensity.

\end{abstract}

\section{Introduction}
\label{Intro}

Galactic Cosmic Rays (GCRs)  continuously impinge on Earth’s atmosphere, where they initiate cascades of secondary particles detectable at ground level. Since their discovery, systematic efforts have been devoted to understanding their origin, composition, and interaction with the Earth’s environment. An initial key insight was that the intensity of cosmic radiation at the Earth’s surface is not uniform over the globe but exhibits a latitude dependence arising from the influence of the geomagnetic field on the trajectories of charged primaries. This so-called latitude effect was first quantitatively analyzed in the early 1930s by Arthur H. Compton and collaborators~\cite{Compton1933}, who obtained measurements from worldwide sea expeditions, finding an increase in GCR intensity with increasing geomagnetic latitude, consistent with theoretical expectations based on geomagnetic rigidity cutoffs. 

Additional historical measurement campaigns in various geographical locations were organized in those years by several groups~\cite{Riggi2023}, confirming that at sea level cosmic ray intensity is significantly higher at high latitudes compared to equatorial regions, directly reflecting the shielding effect of the Earth’s nearly dipolar magnetic field on low-energy primaries. 

More recently, modern latitude surveys using autonomous detectors on sea-going vessels~\cite{Saraiva2020,Garcia2021,Heber2022,Suttikulbutr2025,Cerasole2025}
have revisited these classical measurements with improved instrumentation and extended coverage, confirming the latitude effect with higher precision and over broader latitude intervals.

This is also the case of a
dedicated experiment like PolarquEEEst, with medium-sized scintillator telescopes used over the last years in various campaigns across Europe and beyond the Arctic Circle~\cite{Abbrescia2020,Abbrescia2023,LaRocca2025}. Organized within the context of the Extreme Energy Events (EEE) Project~\cite{EEE-general}, this initiative has also a high educational and outreach component, with the involvement of students participating in different ways to the construction and operation of the detectors and in data analysis sessions.

The present work reports the results
of measurement carried out aboard the
Amerigo Vespucci Italian training ship in 2022, traversing
a range of latitudes while circumnavigating Italy
and enabling an almost continuous, high-resolution mapping of cosmic ray intensity at sea level.

Data reported in the present paper were taken with a detector of the so-called POLA-R series, namely POLA-02,  which is an exact replica of three other scintillator telescopes (POLA-01, POLA-03 and POLA-04) used in other measurement campaigns at different latitudes and permanently installed since 2019 in a high latitude site at Ny-Ålesund (79$^\circ$N), in the Svalbard archipelago. The present set of data, which partially overlap with measurements taken with one of these detectors (POLA-01) across Europe~\cite{Abbrescia2023} also allowed to compare data obtained in different campaigns and cross-validate the combined use of the various detectors, also in view of a new campaign of measurements devoted to the study of the knee position joining  arctic measurements with low latitude data.

Section 2 briefly recalls the main parameters of the detection setup (Section 2.1) and describes the geographical and organizational aspects of the sea mission (Section 2.2), the data selection and corrections (Section 2.3) and the procedures used for normalization to previous data (Section 2.4). Section 3 discusses the obtained results and their comparison to previous findings. Some concluding remarks are reported in Section 4.

\section{Experimental setup}
\label{Expsetup}

\subsection{The POLA-R detectors}
\label{Detectors}

The EEE Project~\cite{EEE-general}  operates since 2007 a large set of cosmic ray telescopes based on Multigap Resistive Plate Chambers. 

In 2018, the MRPC telescopes of the EEE Project were complemented by a set of medium-sized scintillator-based telescopes (POLA-R detectors), which have been then used in various measurement campaigns across Europe,  in the Arctic and in the Mediterranean. As said, three of them are installed, since 2019, at Ny-Ålesund, in the Svalbard archipelago. These detectors were already described in previous papers~\cite{Abbrescia2020,Abbrescia2023,LaRocca2025,Riggi2025,Abbrescia2026a,Abbrescia2026b}, hence only a brief overview of their main characteristics will be given here.

\begin{figure}
\includegraphics[width=0.45\textwidth]{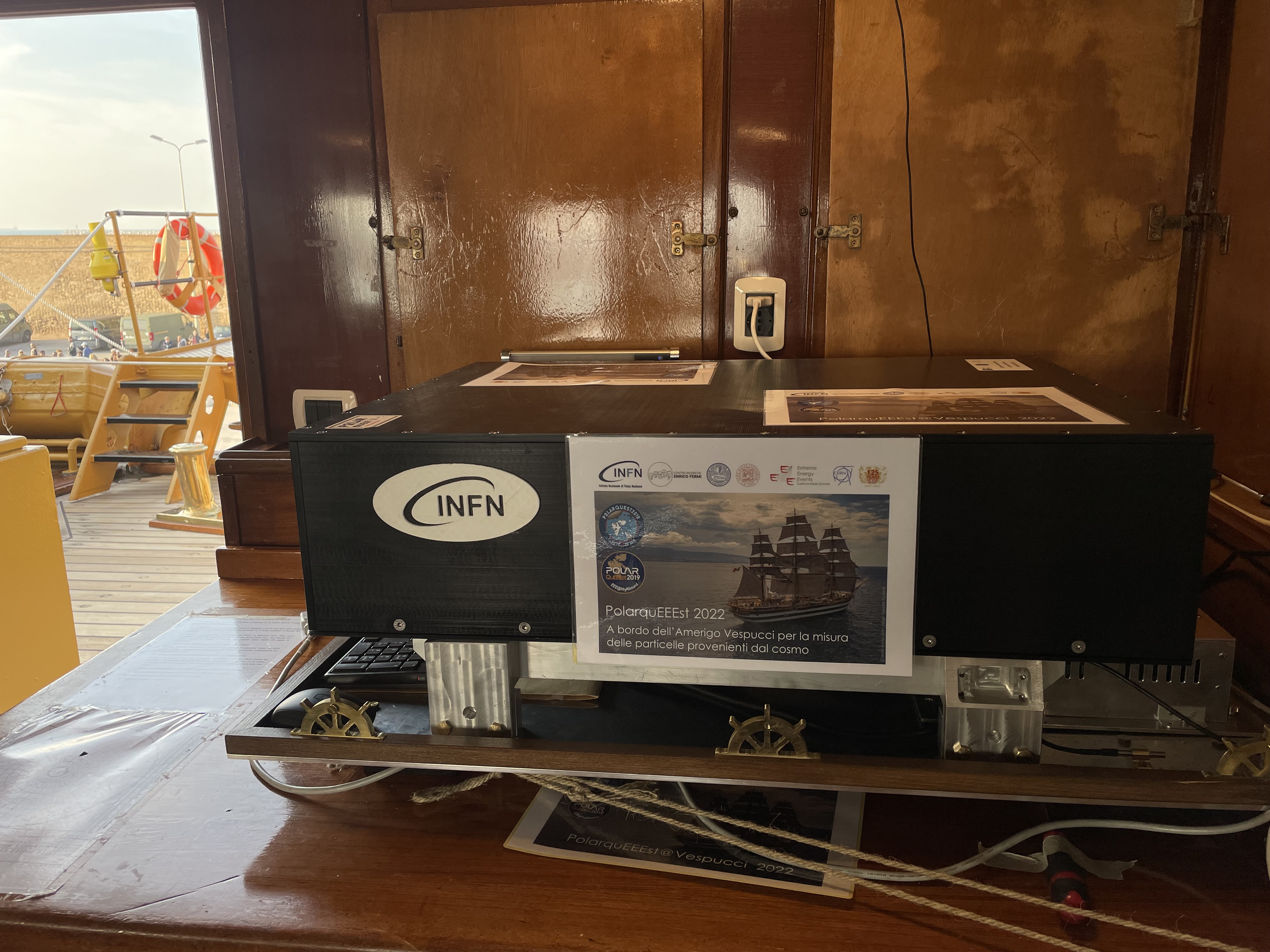}
\caption{The POLA-02 detector installed on a workbench in the “Nautical Training Room” located on the foredeck of the training ship Amerigo Vespucci (Credits: PolarquEEEst).}
\label{fig:site}       
\end{figure}

\begin{figure}[h]
\includegraphics[width=0.50\textwidth]{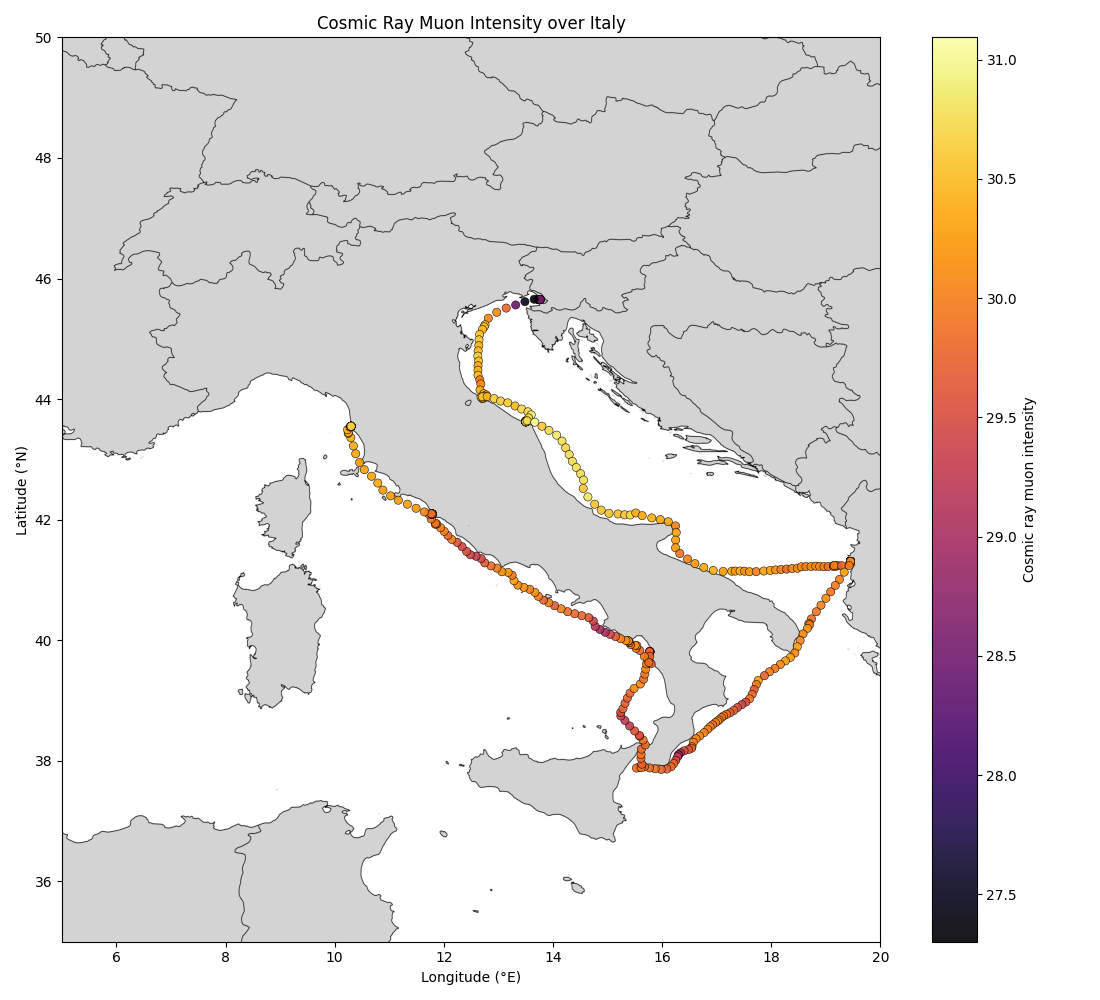}
\caption{Route followed during the voyage of the Amerigo Vespucci ship with the POLA-02 detector on board. The colors indicate the variation of the cosmic ray rate measured by the detector, after correction for the barometric effect.}
\label{fig:2}       
\end{figure}

Each POLA-R detector is made of two planes of plastic scintillators, with 4 tiles of (30 $\times$ 20) cm$^2$, separated by a vertical distance of 11 cm. The overall sensitive area of each detection plane is (40 $\times$ 60) cm$^2$. The detector is enclosed, together with its electronics, in a light-tight box. The scintillation light produced in each tile by the passage of ionizing particles is read out by a pair of Silicon Photomultipliers (SiPM). The trigger for the data acquisition is provided by a coincidence between the top and bottom planes, 
requiring at least three signals from different SiPMs (majority logic), with two SiPMs belonging to one plane and the third to the other plane. 
Various environmental sensors (temperature, pressure, etc.) and a GPS-based synchronization system complement each detector.
 
\subsection{The new data taking on board the Italian training ship Amerigo Vespucci}

In October 2022, one of the POLA-R detectors (POLA-02) was installed aboard the Amerigo Vespucci Italian training ship (Fig. 1), in the framework of a joint collaboration between the University of Bari and
the Italian Navy, to collect data during a voyage around the Italian peninsula. Within joint educational activities, the POLA-02 detector had previously been installed in a school in Oslo (Norway) in 2018 and the following year moved to Bologna (Italy) for further developments and experimental upgrades. 

Following the installation of POLA-02 onboard on October 8, 2022, the ship remained in port throughout the day and departed the next day to inaugurate the Barcolana regatta in Trieste, returning to port in the afternoon. The ship departed again on October 10, reaching Rimini the following morning after a day’s journey and arriving in Ancona the day after. In both cases, the ship stayed in port for only a few hours. On average, the ship traveled at night and remained in port, at least partially, during the day. The ship mostly operated under motor power at speeds between 4-5 knots, with sails deployed only between the Gulf of Taranto and Calabria.

On the evening of October 11, the Vespucci headed out again towards Durr\"es (Albania), where it arrived three nights later. The ship stayed in Durr\"es for five nights before departing once more. It passed by Santa Maria di Leuca, crossed the Gulf of Taranto, sailed along the southern coast of Calabria, passed through the Strait of Messina, and made a brief stop at Scalea, where it remained offshore. The voyage continued to Civitavecchia and finally to Livorno, where the detector was uninstalled on October 29. The route followed during the voyage is shown in Fig. 2, where the colors indicate the variation of the cosmic ray rate measured by the detector along the route, after correction for the barometric effect.

The journey lasted nearly 21 days in total, during which the detector was operational for 95.6 \% of the time. Overall, the range of latitudes covered during the voyage extended from 38°N to 46°N, partially overlapping with the data previously acquired by the twin detector POLA-01 during a previous car journey across Italy in 2018-2019~\cite{Abbrescia2023}. 

Figure 3 shows the values of the latitude (top), longitude (middle) and vertical component of the geomagnetic field (bottom) as a function of the time elapsed during the travel. Geographical coordinates were extracted by the GPS system associated to the detector, while the geomagnetic field was evaluated by the IGRF model~\cite{IGRF} for each given location and period.

\begin{figure}[h]
\includegraphics[width=0.50\textwidth]{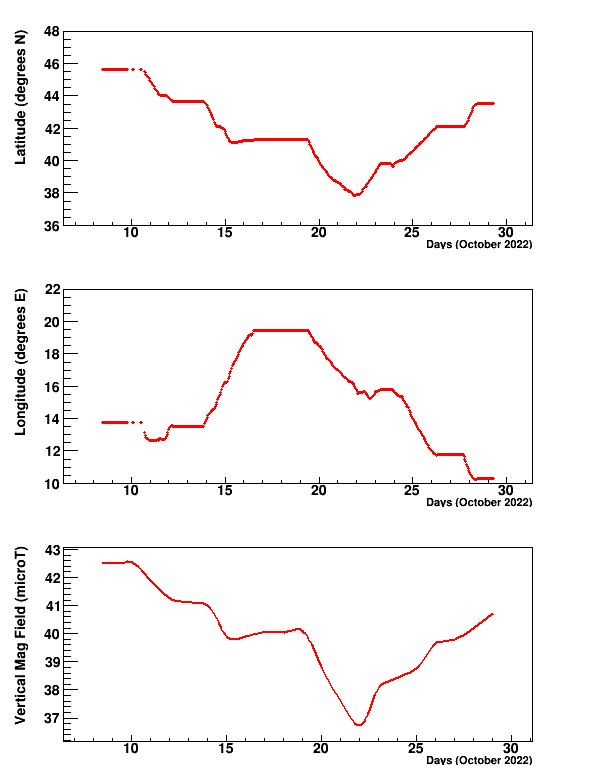}
\caption{Geographical latitude (top), longitude (middle) and vertical component of the geomagnetic field (bottom) during the journey of the Amerigo Vespucci discussed in the paper.}
\label{fig:3}       
\end{figure}

As with the data obtained during previous expeditions with these detectors, raw data  were transmitted to the Bologna Computing Centre CNAF, where they underwent preprocessing.  Events were sorted into one-minute time steps to evaluate the measured rate and check for any changes in the operating conditions. 

In addition to the trigger condition used during data taking (defined as majority), requiring at least 3 out of 4 SiPMs fired, the rate was also evaluated under more restrictive conditions, where all 4 SiPMs from the two scintillator tiles provided signals (the “4AND” condition). Off-line analysis demonstrated that on average, the event rate under the majority condition is  about 2 Hz higher than that obtained under the 4AND condition, both rates averaging around 30 Hz.

\subsection{Preliminary corrections and data selection}
\label{Operations}

All data were preliminarly corrected for the effect of the
atmospheric pressure variations, as described in other recent analyses of data collected by these detectors~\cite{Abbrescia2020,Abbrescia2023,LaRocca2025,Riggi2025,Abbrescia2026a,Abbrescia2026b}.
The barometric coefficient was evaluated by a linear regression between the quantities (R - R$_{avg}$) and log($\Delta  P/P_{avg}$), where P, R are the atmospheric pressure and the rate, P$_{avg}$ and R$_{avg}$  their average values and $\Delta P$ = P - P$_{avg}$, as shown in Fig. 4. The red curve shows the result of the exponential fit to the dataset. The value of the barometric coefficient turned out to be (-0.228 $\pm$ 0.009) \%/hPa, with a reference pressure of 1026.03 hPa.
 
\begin{figure}[h]
\centering
\includegraphics[width=0.45\textwidth]{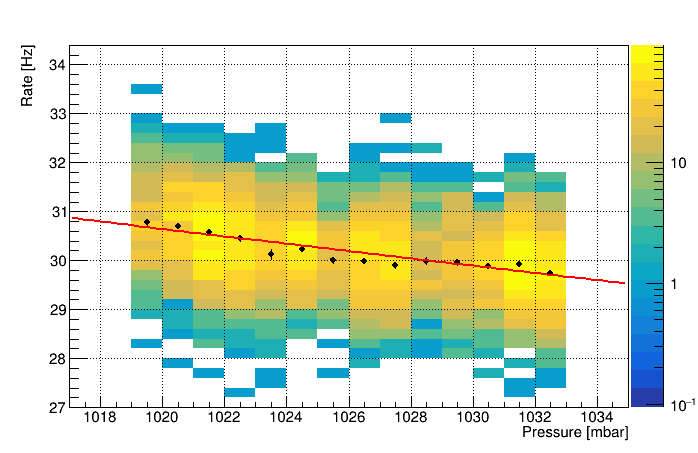}
\caption{Correlation between the atmospheric pressure and the detector rate, to extract the value of the barometric coefficient. The red curve shows the exponential fit to the dataset.}
\label{fig:4}       
\end{figure}

To ensure data quality, similar cuts to those applied to other detectors of the POLA-R family were implemented. A status flag removing events with unphysical information concerning the atmospheric pressure and number of GPS satellites seen was applied. Measured rates were also checked, imposing the condition 
(R$_{4AND}$ $>$ 10 Hz, R$_{maj}$ $>$ 10 Hz, (R$_{maj}$ –R$_{4AND}$)/R$_{maj}$ $<$ 0.2). Moreover, a loose cut on the temperature of the sensor placed close to the detector (15 °C $<$ T $<$ 40 °C)  was also considered.
The cuts reported above are the most relevant ones; additional minor selection criteria were also applied, resulting in a negligible reduction of the overall statistics.

Although the changes in the inclination of the detector planes with respect to the vertical, originated by the motion of the vessel, may  in principle affect the measured rate, due to the angular acceptance of the telescope, we verified that the maximum off-axis angle, as measured during the trip with an inclination sensor, was negligible, with respect to its impact on the measured rate.

After the application of all cuts, roughly 19 \% of the measurements were discarded.
With these quality cuts, the behavior of the event rate is shown in Fig. 5 as a function of the time during the travel, together with the atmospheric pressure and detector temperature.

\begin{figure} [h]
\centering
\includegraphics[width=0.45\textwidth]{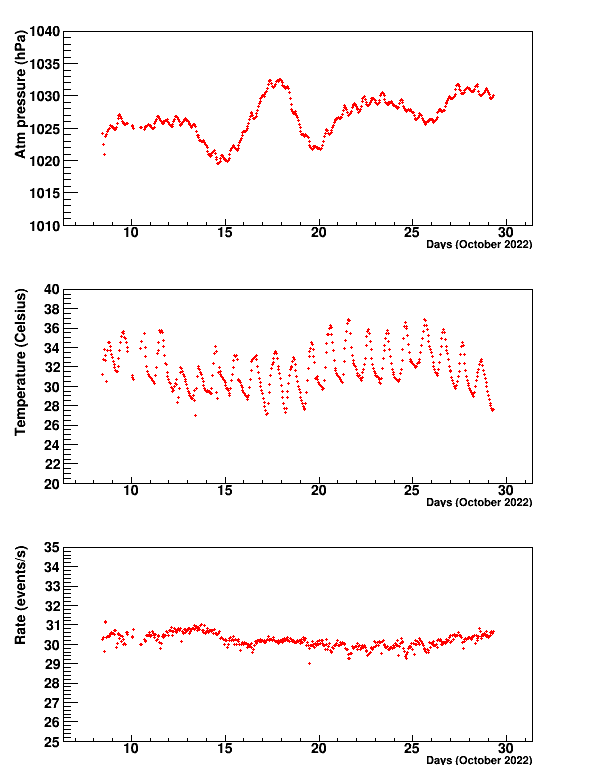}
\caption{Atmospheric pressure (top), temperature (middle) and rate under majority trigger condition, corrected for the barometric effect (bottom), as a function of the time during the journey. }
\label{fig:5}       
\end{figure}

The absolute detection efficiency of the POLA-R detectors had been previously measured against an external detector able to track particles from the secondary cosmic radiation, mostly GeV muons and energetic ($>$ 10 MeV) electrons, and found to be about 95\%.
Continuous monitoring of individual SiPM efficiencies over time was achieved by comparing the number of events with three and four SiPMs firing, following a method 
already adopted in other investigations carried out with this kind of POLA-R detectors~\cite{Abbrescia2020,Abbrescia2023,LaRocca2025,Riggi2025,Abbrescia2026a,Abbrescia2026b}. Although the effect of local temperature on the SiPM response is partially compensated by the electronics providing the bias voltage to the devices, some residual temperature dependence may still be present. This effect is expected to be particularly relevant at very high temperatures, such as those reached during daylight, when the SiPM operating temperatures increase, potentially leading to a decrease in their detection efficiency.
To account for these possible variations, the measured event rates, under both the 4AND and majority conditions, were corrected for the detection efficiencies of the individual SiPMs contributing to a given event, which were evaluated directly from the data\footnote{The efficiency of individual SiPMs evaluated directly from the data is referred to as pseudo-efficiency; its definition is given in \cite{Abbrescia2026a}.}. After this correction, the rates obtained under the two trigger conditions were found to be consistent with each other. Therefore, in the following, the term "rate" is used generically to refer to the event rate corrected for efficiency, regardless of the trigger condition.

After applying the quality cuts and efficiency correction to compensate temperature fluctuations, the measured rates must be further adjusted to account for possible temporal variations in the cosmic ray flux during the 21-day measurement campaign. These variations, which may occur independently of geomagnetic latitude and could be associated with solar activity or transient solar events, may affect the measured particle rates and partially mask the latitude dependence investigated in this study.
The campaign took place in October 2022, during the ascending phase of solar cycle 25. Evidence of temporal variations during the measurement period was found in the time evolution of the count rates recorded by the three POLA-R detectors operating at fixed locations in Svalbard. In particular, all three detectors showed a consistent and marked rate variation around 16 October 2022. This feature was also observed by several neutron monitor stations worldwide, supporting the interpretation of a variation in the primary cosmic ray flux rather than an effect related to the measurement conditions or detector location.

To account for these temporal variations, the data collected at different latitudes during the Vespucci campaign were corrected using the time-dependent trend measured by one of the POLA-R detectors operating continuously at a fixed location in Svalbard (POLA-01). This reference rate was used to derive a time-dependent correction factor, allowing variations in the cosmic ray flux over the measurement period to be taken into account independently of the latitude-dependent effects under investigation.

The resulting correction to the Vespucci data was relatively small, ranging from -3.3\% to +1.8\%. After applying this correction, the resulting count rates were analyzed as a function of geomagnetic latitude and compared with those obtained during previous measurement campaigns.

\subsection{Normalization to our previous data}

The comparison between the data collected by the POLA-02 detector during the Vespucci campaign in October 2022 and those acquired by POLA-01 during its journey toward the North Pole~\cite{Abbrescia2020} and across Italy and Europe between July 2018 and April 2019~\cite{Abbrescia2023} requires the use of appropriate normalization factors. Since the two campaigns were carried out in different periods and under substantially different experimental conditions, the POLA-01 data collected during the journey toward the North Pole were selected as the reference dataset. This choice follows the same approach previously adopted to compare the data acquired during the measurements by car on the road~\cite{Abbrescia2023} with those collected aboard the sailing boat during the journey toward the North Pole~\cite{Abbrescia2020}. The normalization factors were therefore determined with respect to this reference dataset, as described below, and the resulting values are summarized in Table \ref{table_1}.

A first normalization factor must account for the different shielding effects of the materials surrounding the detectors during data acquisition. In particular, POLA-01, mounted on the deck of the Nanuq sailboat, was positioned beneath relatively thin layers of lightweight materials, resulting in a limited amount of material above the detector. In contrast, POLA-02 collected data inside the Vespucci's "Nautical Training Room", where the surrounding structure and materials provided additional shielding. To evaluate this effect, an outdoor measurement lasting approximately 1.5 hours was conducted at the beginning of the Vespucci campaign, before the detector was installed indoors. From this measurement, it was determined that the indoor installation resulted in a 2.3 \% decrease in the measured rate.

Other normalization factors account for seasonal variations in the cosmic-ray flux, mainly related to atmospheric conditions, and for long-term variations associated with the 11-year solar cycle. In particular, the solar minimum between Cycles 24 and 25 occurred in December 2019, while the Vespucci campaign took place in October 2022, during the ascending phase of Solar Cycle 25. To account for these effects, data from other POLA-R detectors currently installed in the Svalbard islands and operational since 2019 were used to parameterize the rate variation over time. The observed trend was modeled as the sum of two sinusoidal components, with periods of 365 days and 3942 days, respectively, to account for the annual modulation and the longer-term variation associated with the solar cycle. This parametrization reproduces the maximum rate observed during the solar minimum at the end of 2019.
 Using this parameterization, it was determined that the rate in October 2022 was 0.2 \% greater compared to that measured in August 2018, during the campaign on sailboat Nanuq.
 
An additional normalization that must be applied arises from a difference in the reference pressure used for the barometric effect correction. For POLA-01, the reference pressure was 1011.88 hPa, whereas for the current analysis it is 1026.03 hPa. Therefore, the rates measured during the Vespucci campaign must be increased by 3.2\% to normalize them to the POLA-01 reference.
 
Finally, in previous analyses of POLA-01 data, the absolute detection efficiency was taken into account when determining the measured particle rates. The same approach is adopted in the present analysis to ensure consistency with the previously published results. The absolute detection efficiency, estimated from the commissioning measurements performed at CERN, is approximately 95\%, with small differences observed among detectors of nominally identical design. Accordingly, an additional normalization factor was applied to account for the absolute detection efficiency in the present dataset.

Therefore, an overall normalization factor of 1.113 must be applied to the POLA-02 data, corresponding to an increase of approximately 11.1\%, to ensure consistency with the POLA-01 reference dataset.

\begin{table}[htbp]
\centering
\caption{Normalization factors applied to the POLA-02 data to allow comparison with the POLA-01 dataset.}
\label{table_1}
\begin{tabular}{lc}
\hline
\textbf{Source} & \textbf{Normalization factor} \\
\hline
Material budget                  & 1.023 \\
Solar cycle/seasonal variations   & 0.998 \\
Average pressure                  & 1.032 \\
Absolute efficiency               & 1.056 \\
\hline
\textbf{Total}                    & \textbf{1.113} \\
\hline
\end{tabular}
\end{table}

Systematic uncertainties were evaluated following the procedure described in the previous analysis \cite{Abbrescia2023}, with specific updates to account for the characteristics of the new dataset.
The pressure correction was retained unchanged, as the barometric coefficient measured in the new dataset was found to be compatible, within uncertainties, with the value obtained in the previous analysis. Accordingly, the relative systematic uncertainty was set to 0.5\%, following the previous study.
The contribution from altitude was considered negligible, as all measurements were performed at sea level. Similarly, the effects of detector inclination and orientation were verified to be negligible in the new dataset.
Temporal variations unrelated to the latitude dependence were corrected using an independent reference detector of the same type, operated at a fixed location, as described in Section \ref{Operations}. The robustness of this correction was assessed by repeating the procedure using a second reference detector, and the resulting relative difference was used to estimate a systematic uncertainty of 0.95\%.
The seasonal/solar cycle normalization was modeled using two sinusoidal components. The statistical uncertainty associated with this procedure was estimated by varying their amplitudes by ±10\% and phases by ±1 week, resulting in a relative uncertainty of 0.6\%.
The detector efficiency uncertainty was reassessed using the rates measured by the four pairs of vertically aligned tiles. The consistency among the corresponding rate trends was used to estimate the associated systematic contribution, resulting in a maximum relative uncertainty of 0.8\%.
Finally, no additional uncertainty was assigned to the material budget, as the differences between indoor and outdoor configurations were accounted for through the normalization procedure applied when comparing the two datasets.
Based on these considerations, summarized in Table \ref{table_2}, the total uncertainty was obtained by adding the individual contributions in quadrature, yielding 1.5\%.

\begin{table}[htbp]
\centering
\caption{Summary of the systematic uncertainty contributions considered in this study.}
\label{table_2}
\begin{tabular}{lc}
\hline
\textbf{Source} & \textbf{Relative uncertainty} \\
\hline
Pressure correction          & 0.5\% \\
Altitude                     & Negligible \\
Inclination/orientation      & Negligible \\
Seasonal/solar cycle effect  & 0.6\% \\
Temporal correction         & 0.95\% \\
Efficiency stability        & 0.8\% \\
Material budget             & Negligible \\
\hline
\textbf{Total}               & \textbf{1.5\%} \\
\hline
\end{tabular}
\end{table}

\section{Results}

Considering the experimental corrections and the normalization to our previous data, the resulting rate measured by POLA-02 was plotted as a function of the geographic latitude. Because of the journey along the Italian coasts, a range of latitudes was explored twice, across the Adriatic and Tyrrhenian seas (see Fig.2). The two parts of the journey correspond to slightly different values of the longitude. For this reason, in Fig. 6, we show the corrected rate measured during the outward trip (filled red symbols) and the return trip (open red symbols), while blue triangles represent the round-trip data, obtained by combining all measurements at the same latitude. For better visualization, only statistical errors are reported in the plot. Despite large fluctuations we may note a slight difference between the two datasets, with larger values generally recorded along the outward trip, where the longitude is higher, and correspondingly the geomagnetic cutoff slightly lower. In any case, the observed differences are consistent with a systematic uncertainty of 1.5\%.

Values obtained in the course of this campaign were compared in Fig. 7 to previously published data obtained with the twin detector POLA-01 travelling across Europe by car (spanning 35$^{\circ}$N - 52$^{\circ}$N) and aboard the sailing vessel Nanuq (67$^{\circ}$N - 82$^{\circ}$N).

The black points are the same as those already reported, while the blue points refer to the new data acquired onboard the Vespucci ship. 
Statistical uncertainties are included but are barely visible in the plot as they are of the same size as the markers, whereas the vertical bars represent systematic uncertainties.

The agreement between the data acquired with the POLA-02 detector and the data reported in \cite{Abbrescia2023} is good,  considering that the measurements were taken using two different detectors - although built with the same construction characteristics - and over a time span of approximately four years.
This result confirms the possibility of using the POLA-02 detector to carry out new measurement campaigns, covering latitude ranges not yet explored with POLA-01, which is now permanently installed in the Svalbard Islands.

To complete the comparison with the previously published data, Fig. 8 shows the particle rate measured as a function of the vertical geomagnetic cutoff, for both the POLA-01 data and the new POLA-02 data. 

The trend of the measurements was then fitted using available theoretical functions.

Although sometimes other coupling functions have been used, 
the Dorman function~\cite{Dorman2009} is a widely used, empirical, parameterized function in cosmic ray physics that represents the integral response function of a neutron monitor (or other particle detector) as a function of the geomagnetic cutoff rigidity.

The dependence of the cosmic ray rate on the vertical geomagnetic cutoff R$_c$ (at 20 km) was then modelled by the  function

$$ R = R_0 (1-e^{-\alpha R_c^{-k} } ) $$

\noindent where R is the rate, R$_0$ is a normalization factor and $\alpha$, k are two fit parameters.

The data reported in Fig. 8 were fitted by the previous equation, obtaining $\alpha$ = 6.97 $\pm$ 0.54 and k=0.45 $\pm$ 0.04. 
It must be noted that the values of these coefficients may largely
vary, depending on the range of geomagnetic cutoff explored and on 
the solar periods. In our case the availability of data taken
at geomagnetic cutoffs close to zero is believed to further
constrain the fit shape.


\begin{figure}[h]
\centering
\includegraphics[width=0.45\textwidth]
{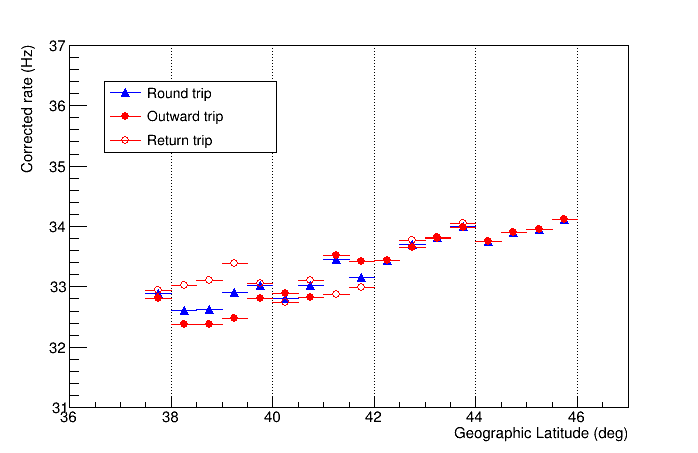}
\caption{Cosmic particle rate measured by the POLA-02 detector (blue triangles) as a function of geographic latitude. Also shown are the measurements collected during the two legs of the journey: the outward trip across the Adriatic Sea (filled red symbols) and the return trip across the Tyrrhenian Sea (open red symbols).}
\label{fig:6}      
\end{figure}

\begin{figure}
\centering
\includegraphics[width=0.45\textwidth]
{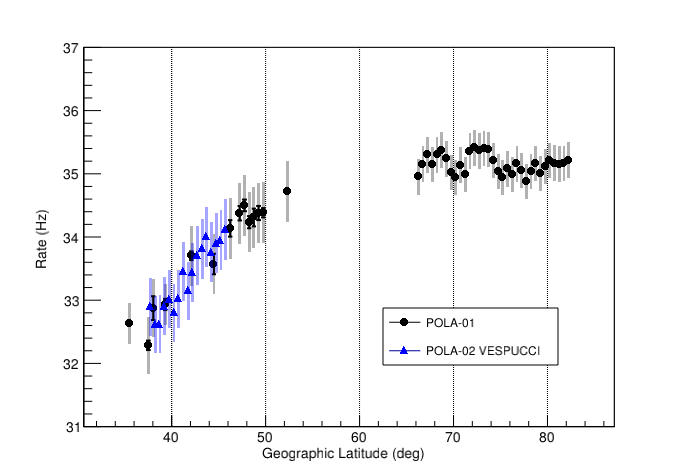}
\centering
\caption{Cosmic particle rate measured by the POLA-01 (black dots) and POLA-02 (blue triangles) detectors as a function of the  geographical latitude.}
\label{fig:7}       
\end{figure}

\begin{figure}
\centering
\includegraphics[width=0.48\textwidth]
{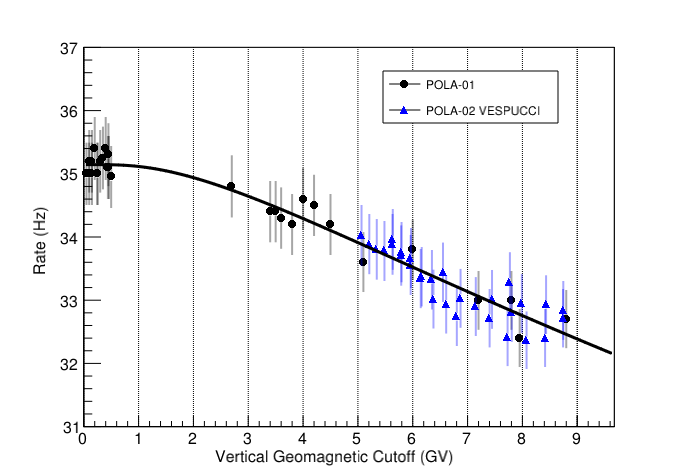}
\centering
\caption{Corrected rate as a function of the vertical geomagnetic cutoff, collected during the measurement campaign aboard the Amerigo Vespucci (blue triangles). Data also include previous measurements obtained with the POLA-01 detector (black dots).  }
\label{fig:8}       
\end{figure}

\section{Conclusions}

In the present investigation, we considered a dataset of cosmic ray rates obtained by a scintillator telescope installed aboard the Amerigo Vespucci ship during a three-week voyage in the Mediterranean, spanning approximately 10$^{\circ}$ both in latitude and longitude. Although the range of geographical coordinates covered in this case is narrower than that of  other expeditions travelling worldwide, it yielded a dataset directly comparable to previous measurements taken with a twin detector over a wider latitude span. This provided a valuable cross-calibration procedure especially in view of a subsequent  campaign designed to cover the 50$^{\circ}$N - 70$^{\circ}$N latitude range with the same  detector. This follow-up campaign has already concluded at the end of 2025, using a vehicle  traveling between Italy and Norway, and the data are currently being analyzed.

The present results  also highlight a weak yet non-negligible dependence on geographic longitude, which can influence the results through variations in the geomagnetic cutoff, an aspect which must be taken into account when planning precision measurements of the cosmic ray flux.

The results of this investigation complement those obtained by the EEE Collaboration during campaigns conducted over the last years in various parts of Europe, spanning from mid-latitude regions up to and beyond the Arctic Circle. The POLA-R medium-sized cosmic ray detectors have been used, transported by car, small vessel, and large ships, adding mobile coverage to the
long-term precision measurements collected by the permanent PolarquEEEst station  in the high latitude  Svalbard archipelago.

Finally, the importance of involving school teams in these activities has been once more demonstrated. Several school teams have participated to all steps of these campaigns, first of all in the construction, commissioning and installation of these detectors, as well as in data analysis sessions of the measured data. This is also the spirit behind the new measurements carried out between Italy and Norway, where several outreach and educational events were organized along the car route, which will be described in a forthcoming paper.

\begin{acknowledgements}

The authors are grateful to the University of Bari and the Italian Navy for enabling, through their
agreement, the installation and operation of the detectors on board the Amerigo Vespucci during
the 2022 measurement campaign. We are grateful to all students and teachers who contributed to the construction of the POLA-R detectors at
CERN, its commissioning and monitoring activities. Finally, we also thank the personnel of CNAF and ReCaS for providing data storage and
computing support for the EEE and PolarquEEEst experiments.

\par\addvspace{17pt}\noindent\textbf{Funding}
The Extreme Energy Events (EEE) Project is funded by the “Enrico Fermi” Historical Museum of Physics, and Research and Study
Centre (CREF) and the National Institute for Nuclear Physics (INFN),
and is supported by the Italian Ministry of University and Research.

\par\addvspace{17pt}\noindent\textbf{Data availability}
The datasets analysed during the current study are available from the corresponding author on reasonable request.

\par\addvspace{17pt}\noindent\textbf{Code Availability Statement} This manuscript has no associated
code/software.

\par\addvspace{17pt}\noindent\textbf{Competing Interests} The authors have no competing interests to declare that are relevant to the content of this article.

\par\addvspace{17pt}\noindent\textbf{Authors Contributions} All authors contributed equally to either the data taking or the analysis described in this work, commented on previous versions of the manuscript, and read and approved the final manuscript.

\end{acknowledgements}

\end{document}